\documentclass[aps,physrev,reprint,amsmath,amssymb]{revtex4-2}

\usepackage[T1]{fontenc}
\usepackage{lmodern}
\usepackage{bm}
\usepackage{microtype}
\usepackage[hidelinks,bookmarksnumbered,pdfusetitle]{hyperref}

\renewcommand{\Phi}{\varPhi}
\renewcommand{\Psi}{\varPsi}
\renewcommand{\Lambda}{\varLambda}
\renewcommand{\Delta}{\varDelta}
\renewcommand{\Omega}{\varOmega}
\renewcommand{\Pi}{\varPi}
\DeclareSymbolFont{isoupright}{U}{eur}{m}{n}
\DeclareMathSymbol{\variation}{\mathord}{isoupright}{"0E}
\DeclareMathSymbol{\krondelta}{\mathord}{isoupright}{"0E}
\DeclareMathSymbol{\levicivita}{\mathord}{isoupright}{"22}
\DeclareMathSymbol{\partialop}{\mathord}{isoupright}{"40}
\DeclareMathOperator{\tr}{tr}

\newcommand{\ii}{\mathrm{i}}
\newcommand{\psu}{\mathfrak{psu}}
\newcommand{\su}{\mathfrak{su}}

\begin{document}

\title{Projected Yangian Symmetry in a Planar \texorpdfstring{\(\mathcal N=2\)}{N=2} Orbifold Theory}
\author{Kaizheng Xu}
\author{Xinyu Zhang}
\email{xinyu.zhang@zju.edu.cn}
\affiliation{Zhejiang Institute of Modern Physics, School of Physics, Zhejiang University,
866 Yuhangtang Rd, Hangzhou, Zhejiang 310058, China}
\date{\today}

\begin{abstract}
Orbifold projections of \(\mathcal N=4\) supersymmetric Yang-Mills
theory can preserve planar integrability while breaking some of the
superconformal generators of the underlying Yangian.
We introduce a projected Yangian for an \(\mathcal N=2\)
orbifold theory. Its action on the interacting fields builds on
our realization of the hidden \(\mathcal N=4\) superconformal
symmetry and respects the colour structure of the quiver.
We verify that the resulting nonlocal transformations preserve
all equations of motion.
\end{abstract}
\maketitle

\section{Introduction}

In four dimensions, \(\mathcal N=4\) super Yang-Mills (SYM) is the
unique maximally supersymmetric gauge theory, up to the choice of gauge
group. In the planar limit, integrability provides powerful methods
for computing many of its observables~\cite{Beisert:2010jr}.
The underlying infinite-dimensional algebra of nonlocal symmetries
has been identified as the Yangian \(Y[\psu(2,2|4)]\)~\cite{Dolan:2003uh}.
Subsequent work established Yangian invariance for colour-ordered
scattering amplitudes at tree level~\cite{Drummond:2009fd} and for smooth
supersymmetric Wilson loops to leading order at both weak and strong
coupling~\cite{Muller:2013rta}.
Yangian transformations were later defined directly on the interacting
fields of the planar theory and shown to preserve the equations of
motion~\cite{Beisert:2017pnr} and the action~\cite{Beisert:2018zxs}.

An important question is whether integrability survives a reduction of
supersymmetry and, when it does, what symmetry structure underlies it.
The \(\mathcal N=2\) superconformal gauge theories obtained by orbifolding
\(\mathcal N=4\) SYM~\cite{Kachru:1998ys,Lawrence:1998ja} provide a natural
setting for this investigation. At the orbifold point, all planar
correlation functions of the orbifold theories in the
untwisted sector coincide with those of \(\mathcal N=4\) SYM, modulo
the rescaling of the gauge coupling constant~\cite{Bershadsky:1998cb}.
The planar integrability that these theories inherit from
\(\mathcal N=4\) SYM~\cite{Beisert:2005he,Solovyov:2007pw} suggests
that the Yangian survives in some form.
It remains to determine the precise form of this symmetry in the
orbifold theories, define its action on the interacting fields,
and test whether the resulting transformations preserve the equations
of motion and the action.

The orbifold projection preserves \(\mathcal N=2\) superconformal
symmetry with algebra \(\su(2,2|2)\). Since \(Y[\psu(2,2|4)]\)
contains the full \(\su(4)\) R-symmetry algebra at level zero,
a first question is how to realize the generators broken by the
projection. Fields related by an R-symmetry rotation in the parent
theory may belong to different gauge representations after projection.
The original rotation leaves colour indices unchanged and therefore
cannot directly relate these fields in the orbifold theory.
The hidden \(\mathrm{SU}(4)\) R-symmetry introduced
in~\cite{Bertle:2024djm} resolves this obstruction by acting on
\emph{open chains}, which we define as untraced products of fields
and their covariant derivatives.
Our aim is to extend this construction to the full
superconformal algebra and then to a Yangian-like symmetry.

In this paper, we construct a \emph{projected Yangian} for the
\(\mathbb Z_2\) orbifold theory with gauge group
\(\mathrm{SU}(N)_1\times\mathrm{SU}(N)_2\).
By imposing the appropriate colour structure on each open chain,
we define the action of all superconformal generators.
The algebra closes up to terms inherited from field-dependent
gauge transformations and the Dirac equations in the parent theory.
We verify that all equations of motion of the descendant
theory satisfy both the weak and the strong invariance
conditions under the projected Yangian transformations.
The projected coproducts can be reproduced by a single discrete
Drinfeld twist.
We prove that the twist satisfies the two-cocycle condition,
which ensures the coassociativity of these coproducts.

The rest of this paper is organized as follows.
Section~\ref{sec:n4} reviews \(\mathcal N=4\) SYM, its superconformal
symmetry and its Yangian structure.
Section~\ref{sec:orbifold} presents the \(\mathbb Z_2\) orbifold theory
and constructs its hidden superconformal action on open chains.
Section~\ref{sec:projected-yangian} constructs the projected Yangian
and presents the weak and strong invariance tests.
Section~\ref{sec:twist} constructs a Drinfeld twist that reproduces
the projected coproducts.
Section~\ref{sec:conclusion} summarizes the results and discusses
further directions.
Appendix~\ref{app:closure} gives the closure argument for the
superconformal generators.
Appendix~\ref{app:dirac-details} details the invariance calculation
for the Dirac equation of the descendant theory.

\section{Symmetries of \texorpdfstring{\(\mathcal N=4\)}{N=4} SYM}
\label{sec:n4}

\subsection{Fields and \texorpdfstring{\(\mathcal N=4\)}{N=4} superconformal symmetry}

Four-dimensional \(\mathcal N=4\) SYM with gauge group
\(\mathrm{SU}(2N)\) contains a gauge field \(A_{\dot\alpha\beta}\),
four Weyl fermions \(\Psi^a{}_\alpha\), their conjugates
\(\bar\Psi_{\dot\alpha a}\),
and six real scalars \(\Phi^{ab}\).
We represent these adjoint fields by traceless \(2N\times 2N\) matrices.
We use \(\alpha,\beta=1,2\) and \(\dot\alpha,\dot\beta=\dot1,\dot2\)
for spinor indices, and we underline numerical values of the internal
indices \(a,b=\underline{1},\ldots,\underline{4}\).
The fermions of opposite chirality are related by
\((\Psi^a{}_\alpha)^\dagger=\bar\Psi_{\dot\alpha a}\).
The scalars form an antisymmetric tensor subject to the reality
condition
\begin{equation}
  \Phi^{ab}=-\Phi^{ba},
  \qquad
  (\Phi^{ba})^\dagger=\bar\Phi_{ab}=\frac12\levicivita_{abcd}\Phi^{cd}.
  \label{eq:n4-reality}
\end{equation}
We take \(\levicivita^{12}=\levicivita_{12}
=\levicivita^{\dot1\dot2}=\levicivita_{\dot1\dot2}=1\) and
\(\levicivita^{\underline{1234}}=\levicivita_{\underline{1234}}=1\).

With the common coupling prefactor and topological term suppressed,
the Lagrangian is
\begin{widetext}
\begin{equation}
  \begin{aligned}
  \mathcal L_{\mathcal N=4}=\tr\Bigl[
    &-\frac12\levicivita^{\alpha\epsilon}\levicivita^{\gamma\kappa}
       F_{\alpha\gamma}F_{\epsilon\kappa}
     -\frac12\levicivita^{\dot\alpha\dot\epsilon}
       \levicivita^{\dot\gamma\dot\kappa}
       \bar F_{\dot\alpha\dot\gamma}\bar F_{\dot\epsilon\dot\kappa}\\
    &{}+\ii\levicivita^{\dot\kappa\dot\alpha}\levicivita^{\beta\gamma}
       \bar\Psi_{\dot\kappa d}\nabla_{\dot\alpha\beta}\Psi^d{}_\gamma
     -\frac14\levicivita^{\dot\alpha\dot\gamma}\levicivita^{\beta\delta}
       \nabla_{\dot\alpha\beta}\bar\Phi_{ef}
       \nabla_{\dot\gamma\delta}\Phi^{ef}\\
    &{}+\frac{\ii}{2}\levicivita^{\alpha\gamma}
       \bar\Phi_{ef}\{\Psi^e{}_\alpha,\Psi^f{}_\gamma\}
     +\frac{\ii}{2}\levicivita^{\dot\alpha\dot\gamma}
       \Phi^{ef}\{\bar\Psi_{\dot\alpha e},\bar\Psi_{\dot\gamma f}\}
     +\frac1{16}[\bar\Phi_{ab},\bar\Phi_{ef}]
                   [\Phi^{ab},\Phi^{ef}]
  \Bigr].
  \end{aligned}
  \label{eq:n4-lagrangian}
\end{equation}
\end{widetext}
Here the covariant derivative of a matter field \(\mathcal X\) is
\begin{equation}
  \nabla_{\dot\alpha\beta}\mathcal X
  =\partialop_{\dot\alpha\beta}\mathcal X
   +\ii[A_{\dot\alpha\beta},\mathcal X],
  \label{eq:n4-covariant-derivative}
\end{equation}
and the field strength decomposes into symmetric spinors
\(F_{\alpha\beta}\) and \(\bar F_{\dot\alpha\dot\beta}\) as
\begin{equation}
  \partialop_{\dot\alpha\beta}A_{\dot\gamma\delta}
   -\partialop_{\dot\gamma\delta}A_{\dot\alpha\beta}
   +\ii[A_{\dot\alpha\beta},A_{\dot\gamma\delta}]
   =\levicivita_{\dot\alpha\dot\gamma}F_{\beta\delta}
    +\levicivita_{\beta\delta}\bar F_{\dot\alpha\dot\gamma}.
  \label{eq:n4-field-strength}
\end{equation}

The theory is invariant under the \(\mathcal N=4\) superconformal
symmetry with algebra \(\psu(2,2|4)\). Each generator
\begin{equation}
 \begin{aligned}
  J\in\bigl\{&
    P_{\dot\alpha\beta},K^{\beta\dot\alpha},
    L^\alpha{}_\beta,\bar L^{\dot\alpha}{}_{\dot\beta},D,R^a{}_b,\\
    &Q_{a\beta},\bar Q_{\dot\alpha}{}^b,
    S^{\beta a},\bar S_b{}^{\dot\alpha}
  \bigr\}
 \end{aligned}
 \label{eq:n4-generators}
\end{equation}
leaves the action \(S\) invariant,
\begin{equation}
  J\triangleright S
  =\breve{\mathcal X}_N\bigl(J\triangleright\mathcal X^N\bigr)=0.
  \label{eq:n4-action-invariance}
\end{equation}
Here \(\mathcal X^N\) denotes a field component, and the variation
of \(S\) with respect to it gives
\(\breve{\mathcal X}_N=\variation S/\variation\mathcal X^N\).
Contraction over \(N\) denotes a sum over all fields and an integral
over spacetime.

Varying~\eqref{eq:n4-action-invariance} with respect to
\(\mathcal X^M\) gives the off-shell \emph{strong invariance} condition
\begin{equation}
 J\triangleright\breve{\mathcal X}_M
 =-\breve{\mathcal X}_N
       \frac{\variation(J\triangleright\mathcal X^N)}
            {\variation\mathcal X^M},
 \label{eq:strong-level-zero}
\end{equation}
where the combination of equations of motion on the right is fixed
by the field transformations. We impose the equations of motion
\(\breve{\mathcal X}_N=0\) only after \(J\) acts.
Forgetting the specific form of this combination gives the
\emph{weak invariance} condition
\begin{equation}
 J\triangleright\breve{\mathcal X}_M=0\qquad\text{on shell}.
 \label{eq:weak-invariance}
\end{equation}
Weak invariance means that \(J\) preserves the space of solutions
but does not ensure invariance of the action.

\subsection{Yangian structure}

We now take the planar limit of \(\mathcal N=4\) SYM and adopt
the full matrix formulation of Ref.~\cite{Beisert:2018zxs}.
The classical theory admits a Yangian symmetry. It was shown
in~\cite{Beisert:2017pnr,Beisert:2018zxs} that the Yangian
transformations satisfy a strong invariance condition for the
equations of motion and leave the action invariant.

Consider the Yangian \(Y[\mathfrak g]\) of a Lie superalgebra
\(\mathfrak g\) with homogeneous basis \(J^A\) and structure
constants \(f^{AB}{}_C\). In Drinfeld's first
realization~\cite{Drinfeld:1985rx,Drinfeld:1986in}, this
infinite-dimensional Hopf superalgebra is generated by \(J^A\)
at level zero and \(\widehat J^A\) at level one.
The defining relations are
\begin{equation}
  [J^A,J^B\}=\ii f^{AB}{}_C J^C,
  \qquad
  [J^A,\widehat J^B\}=\ii f^{AB}{}_C\widehat J^C,
  \label{eq:yangian-relations}
\end{equation}
together with the Serre relations. Brackets and tensor products
are graded. We raise and lower algebra indices with an invariant
non-degenerate bilinear form.

The level-zero generators obey the graded Leibniz rule.
At level one the coproduct reads
\begin{equation}
  \Delta\widehat J^A
    =\widehat J^A\otimes1+1\otimes\widehat J^A
      +f^A{}_{BC}J^B\otimes J^C.
    \label{eq:yangian-level-one}
\end{equation}
The action of the last term depends on the order of the colour
matrices. Iterating the coproduct for \(n\) fields gives the sum
of a \emph{local} part and a \emph{bilocal} part,
\begin{equation}
 \begin{aligned}
  \Delta^{(n-1)}\widehat J^A
    &=\widehat J^A_{\mathrm{loc}}+\widehat J^A_{\mathrm{biloc}}\\
    &=\sum_{k=1}^{n}\widehat J_k^A
      +f^A{}_{BC}\sum_{1\leq j<k\leq n}J_j^B J_k^C.
 \end{aligned}
 \label{eq:yangian-chain}
\end{equation}

For \(\mathfrak g=\psu(2,2|4)\), the level-zero generators
together with the level-one momentum \(\widehat P\) suffice to generate
the entire Yangian~\cite{Beisert:2018zxs}. The remaining level-one
generators follow from the adjoint action in~\eqref{eq:yangian-relations},
and the higher-level generators from further superbrackets subject
to the Serre relations. The coproduct of \(\widehat P\) is
\begin{equation}
 \begin{aligned}
  \Delta\widehat P_{\dot\alpha\beta}
    ={}&\widehat P_{\dot\alpha\beta}\otimes1
        +1\otimes\widehat P_{\dot\alpha\beta}\\
    &{}-L^\gamma{}_\beta\wedge P_{\dot\alpha\gamma}
        -\bar L^{\dot\gamma}{}_{\dot\alpha}\wedge P_{\dot\gamma\beta}\\
    &{}-D\wedge P_{\dot\alpha\beta}
        -\frac{\ii}{2}Q_{c\beta}\wedge\bar Q_{\dot\alpha}{}^c,
 \end{aligned}
 \label{eq:yangian-momentum}
\end{equation}
where the graded wedge is
\begin{equation}
  J_1\wedge J_2
    =J_1\otimes J_2-(-1)^{|J_1||J_2|}J_2\otimes J_1,
\end{equation}
and \(|J|\) denotes Grassmann parity.

In interacting \(\mathcal N=4\) SYM, the level-one analogue of the
strong invariance condition~\eqref{eq:strong-level-zero}
reads~\cite{Beisert:2017pnr,Beisert:2018zxs}
\begin{equation}
 \begin{aligned}
 \widehat J^A\triangleright\breve{\mathcal X}_M
 ={}&-\breve{\mathcal X}_N
       \frac{\variation(\widehat J^A_{\mathrm{loc}}
                          \triangleright\mathcal X^N)}
            {\variation\mathcal X^M}\\
 &{}+f^A{}_{BC}\breve{\mathcal X}_N
       \left[J^B\wedge\frac{\variation}{\variation\mathcal X^M}\right]
          \triangleright(J^C\triangleright\mathcal X^N).
 \end{aligned}
 \label{eq:strong-condition}
\end{equation}
The first term on the right has the form of~\eqref{eq:strong-level-zero}
with \(J\) replaced by \(\widehat J^A_{\mathrm{loc}}\).
The second term involves the same pairs of generators as the
bilocal action~\eqref{eq:yangian-chain}, where \(J^B\) and \(J^C\)
act at distinct sites. Here their actions overlap because \(J^B\)
acts on one of the fields produced by \(J^C\) from \(\mathcal X^N\),
while the variation with respect to \(\mathcal X^M\) removes another.
Thus only nonlinear terms in
\(J^C\triangleright\mathcal X^N\) contribute to this
\emph{overlap term}.

\section{Symmetries of the \texorpdfstring{\(\mathbb Z_2\)}{Z2} orbifold theory}
\label{sec:orbifold}

\subsection{Fields and \texorpdfstring{\(\mathcal N=2\)}{N=2} superconformal symmetry}

We obtain the \(\mathcal N=2\) two-node quiver gauge theory by a
\(\mathbb Z_2\) projection of \(\mathcal N=4\) SYM with gauge group
\(\mathrm{SU}(2N)\).
The orbifold element acts on the fundamental representation of
\(\mathrm{SU}(4)\) with eigenvalues \((s_a)=(+1,+1,-1,-1)\)
and on colour indices by
\(\bm{\tau}=\operatorname{diag}(\bm{I}_N,-\bm{I}_N)\).
Each \(\mathrm{SU}(4)\) index \(a\) contributes a factor \(s_a\) to the
internal sign \(\sigma_{\mathcal X}\) of a field component
\(\mathcal X\). The projection condition reads
\begin{equation}
 \begin{gathered}
 \bm{\tau}\mathcal X\bm{\tau}^{-1}=\sigma_{\mathcal X}\mathcal X,\\
  \sigma_A=1,\qquad \sigma_{\Psi^a}=s_a,\qquad
 \sigma_{\Phi^{ab}}=s_as_b.
 \end{gathered}
 \label{eq:orbifold-projection}
\end{equation}
Since \(s_a^{-1}=s_a\), conjugate fields have the same internal sign.
The projection retains the diagonal \(N\times N\) blocks for
\(\sigma_{\mathcal X}=+1\) and the off-diagonal blocks for
\(\sigma_{\mathcal X}=-1\).
The gauge field is therefore block diagonal. Removing the relative
\(\mathrm{U}(1)\) factor leaves the superconformal quiver theory with
gauge group \(\mathrm{SU}(N)_1\times\mathrm{SU}(N)_2\).

We denote the three complex scalars by \(\bm{X}=\Phi^{\underline{13}}\),
\(\bm{Y}=\Phi^{\underline{14}}\) and \(\bm{Z}=\Phi^{\underline{12}}\).
The internal transformation sends \((\bm{X},\bm{Y},\bm{Z})\) to
\((-\bm{X},-\bm{Y},\bm{Z})\), so the projection gives
\begin{equation}
 \bm{X}=\begin{pmatrix}0&X_{12}\\X_{21}&0\end{pmatrix},
 \bm{Y}=\begin{pmatrix}0&Y_{12}\\Y_{21}&0\end{pmatrix},
 \bm{Z}=\begin{pmatrix}Z_1&0\\0&Z_2\end{pmatrix}.
\end{equation}
The left and right colour indices of \(\mathcal X_{ij}\)
transform under \(\mathrm{SU}(N)_i\) and \(\mathrm{SU}(N)_j\),
respectively. For diagonal blocks we write \(i\) in place of \(ii\).
At each node \(i=1,2\) of the quiver, \(Z_i\) is the complex
scalar in the \(\mathcal N=2\) vector multiplet and transforms
in the adjoint representation of \(\mathrm{SU}(N)_i\).
For \(i\ne j\), \(X_{ij}\) and \(Y_{ij}\) transform in the
bifundamental representation \((\mathbf N_i,\overline{\mathbf N}_j)\).
The \(\mathcal N=1\) chiral multiplets containing \(X_{12}\)
and \(Y_{21}\) form one bifundamental hypermultiplet, and
those containing \(X_{21}\) and \(Y_{12}\) form the
other~\cite{Pomoni:2021pbj}.
Hermitian conjugation reverses the order of the subscripts \(i,j\), as in
\((X_{12})^\dagger=\bar X_{21}\).

We define the \emph{degree} \(d_A\in\{0,1\}\) of each
generator \(J^A\) in~\eqref{eq:n4-generators} by the sign it
acquires under conjugation by the orbifold element,
\begin{equation}
 (-1)^{d_A}=
 \begin{cases}
  +1, & J^A\in\{P_{\dot\alpha\beta},K^{\beta\dot\alpha},
                L^\alpha{}_\beta,\bar L^{\dot\alpha}{}_{\dot\beta},D\},\\
  s_a, & J^A\in\{Q_{a\beta},\bar Q_{\dot\alpha}{}^a,
                  S^{\beta a},\bar S_a{}^{\dot\alpha}\},\\
  s_as_b, & J^A=R^a{}_b.
 \end{cases}
 \label{eq:orbifold-degree}
\end{equation}
Each nonzero term in \(J^A\triangleright\mathcal X\) has internal
sign \((-1)^{d_A}\sigma_{\mathcal X}\), obtained by multiplying
the signs of its constituent fields.
For any \(N\), the generators with \(d_A=0\) preserve the projection
condition~\eqref{eq:orbifold-projection} and hence remain unbroken.
Those with \(d_A=1\) are broken.

The unbroken supercharges carry the \(\mathrm{SU}(4)\) indices
\(a=\underline{1},\underline{2}\). The traceless part of the
corresponding \(2\times 2\) block of \(R^a{}_b\) generates
\(\mathrm{SU}(2)_{\mathrm{R}}\).
We take \(r=-(R^{\underline{1}}{}_{\underline{1}}
+R^{\underline{2}}{}_{\underline{2}})\) as the generator of
\(\mathrm{U}(1)_r\), so that \(r(Q_{a\alpha})=1/2\) and
\(r(Z_i)=-1\). Together with the conformal generators and the
unbroken supercharges, the \(\mathrm{SU}(2)_{\mathrm{R}}\times \mathrm{U}(1)_r\) generators
span the \(\mathcal N=2\)
superconformal algebra \(\su(2,2|2)\).

The \(\mathrm{SU}(2)_{\mathrm{L}}\) rotations of the remaining two internal directions
commute with the unbroken supercharges and thus generate a
flavour symmetry.
Among cyclic \(\mathcal N=2\) orbifold theories, this enhancement
occurs only when the group is \(\mathbb Z_2\)~\cite{Pomoni:2021pbj}.
The unbroken generators span the subalgebra
\begin{equation}
 \su(2,2|2)\oplus\su(2)_{\mathrm{L}}\subset\psu(2,2|4).
\end{equation}
Each generator in this subalgebra maps a field to an expression
with the same two external colour indices. Its action therefore
preserves the colour contractions in gauge-invariant local
operators and extends to the corresponding physical states.

We now take the planar limit at the orbifold point, where the
two gauge couplings are equal.
We work with the single-trace action and vary each diagonal block
as a full \(N\times N\) matrix, including its trace component.
Writing~\eqref{eq:n4-lagrangian} as
\(\mathcal L_{\mathcal N=4}=\tr\mathcal I\), we obtain the projected Lagrangian
\begin{equation}
 \mathcal L_\circ=\sum_{i=1}^2\tr_i\mathcal I_\circ.
 \label{eq:projected-lagrangian}
\end{equation}
The subscript \(\circ\) denotes quantities in the descendant theory.
We obtain \(\mathcal I_\circ\) by restricting the fields in
\(\mathcal I\) to the blocks selected by~\eqref{eq:orbifold-projection}.
The trace \(\tr_i\) is taken in the fundamental representation of
\(\mathrm{SU}(N)_i\).

\subsection{Hidden R-symmetry}

Single-trace operators correspond to cyclic states of the spin
chain~\cite{Minahan:2002ve}. In the orbifold theory, an open chain is
\emph{closeable} if its two free colour indices transform under
the same gauge-group factor and \emph{non-closeable} otherwise.

The Yangian in the parent theory contains the full \(\su(4)\)
R-symmetry algebra at level zero. To realize this subalgebra,
we must go beyond closeable chains. In the hidden R-symmetry
action~\cite{Bertle:2024djm}, a broken generator can turn an
adjoint field into a bifundamental one or vice versa.
With the left colour index fixed, the right index then passes
from one colour space to the other. We preserve the colour
contractions by applying the same exchange to both colour indices
of every field to the right.

Let \(\gamma\) interchange the two colour spaces while leaving
the field species and \(\mathrm{SU}(4)\) indices unchanged,
\begin{equation}
 \begin{aligned}
 \gamma\triangleright X_{12}&=X_{21},
 &\gamma\triangleright Y_{21}&=Y_{12},\\
 \gamma\triangleright Z_1&=Z_2,
 &\gamma^2&=1.
 \end{aligned}
 \label{eq:gamma-action}
\end{equation}
The coproduct of \(\gamma\) is \(\Delta_\circ\gamma=\gamma\otimes\gamma\).
Thus \(\gamma\) acts on each field of an open chain according
to~\eqref{eq:gamma-action}.
The hidden R-symmetry acts with the coproduct
\begin{equation}
 \begin{gathered}
 \Delta_\circ R^a{}_b=R^a{}_b\otimes\Omega^a{}_b+1\otimes R^a{}_b,\\
  \Omega^a{}_b=
 \begin{cases}
  1,&s_a=s_b,\\
  \gamma,&s_a\ne s_b.
 \end{cases}
 \end{gathered}
 \label{eq:hidden-r-coproduct}
\end{equation}

A broken R-symmetry generator thus maps a closeable chain to a
non-closeable one. Retaining the latter allows a second broken
generator to restore closeability. Averaging over the possible starting points
in each trace, one finds that the scalar kinetic terms and
potential at the orbifold point are invariant under the hidden \(\mathrm{SU}(4)\)
R-symmetry~\cite{Bertle:2024djm}.

As proposed in~\cite{Bertle:2024omg}, the broken supercharges can
be defined on open chains through commutators of broken R-symmetry
generators with unbroken supercharges.
In the parent theory, the full R-symmetry algebra and the
unbroken \(\mathcal N=2\) superconformal algebra
together generate \(\psu(2,2|4)\).
The question is to what extent this algebra can be realized
on open chains in the descendant theory.

\subsection{Realization of the superconformal algebra}

Each open chain \(U\) in the parent theory gives rise to two
chains in the descendant theory. We denote by \(\ell_i(U)\) the
chain whose leftmost colour index belongs to \(\mathrm{SU}(N)_i\).

Keeping \(i\) fixed, we now define the action on a single field
by applying \(\ell_i\) to each term in \(J^A\triangleright\mathcal X\),
\begin{equation}
 J^A\triangleright\ell_i(\mathcal X)=\ell_i(J^A\triangleright\mathcal X).
 \label{eq:level-zero-single-field}
\end{equation}

To define the action on longer chains, we extend the
coproduct~\eqref{eq:hidden-r-coproduct} to all superconformal generators,
\begin{equation}
 \Delta_\circ J^A=J^A\otimes\Omega^A+1\otimes J^A,
 \qquad \Omega^A=\gamma^{d_A}.
 \label{eq:projected-level-zero}
\end{equation}

In the descendant theory, let \(U\) and \(V\) be open chains
with compatible colour indices. We implement~\eqref{eq:projected-level-zero}
by defining the action on \(UV\) recursively,
\begin{equation}
 \begin{aligned}
 J^A\triangleright(UV)
   ={}&(J^A\triangleright U)(\Omega^A\triangleright V)\\
   &{}+(-1)^{|J^A||U|}U(J^A\triangleright V).
 \end{aligned}
 \label{eq:projected-product-rule}
\end{equation}
Here \(|U|\) is the total Grassmann parity of \(U\).

The product rule~\eqref{eq:projected-product-rule} extends the
single-field relation~\eqref{eq:level-zero-single-field} to every
open chain in the parent theory.
For the induction step, assume the relation holds for all shorter
chains and both values of \(i\). For nonempty \(U,V\), write
\(\ell_i(UV)=\ell_i(U)\ell_j(V)\), where \(j\) labels the colour
space of the contracted index. The graded Leibniz rule gives
\begin{widetext}
\begin{equation}
 \begin{aligned}
 \ell_i\bigl(J^A\triangleright(UV)\bigr)
  &=\ell_i\bigl((J^A\triangleright U)V\bigr)
    +(-1)^{|J^A||U|}\ell_i\bigl(U(J^A\triangleright V)\bigr)\\
  &=\ell_i(J^A\triangleright U)
      \bigl(\Omega^A\triangleright\ell_j(V)\bigr)
    +(-1)^{|J^A||U|}\ell_i(U)\ell_j(J^A\triangleright V)\\
  &=\bigl(J^A\triangleright\ell_i(U)\bigr)
      \bigl(\Omega^A\triangleright\ell_j(V)\bigr)
    +(-1)^{|J^A||U|}\ell_i(U)
      \bigl(J^A\triangleright\ell_j(V)\bigr)\\
  &=J^A\triangleright\ell_i(UV).
 \end{aligned}
 \label{eq:product-compatibility}
\end{equation}
\end{widetext}
By~\eqref{eq:orbifold-degree}, a generator of degree one reverses
the internal sign of \(U\). At fixed \(i\), the contracted index
then changes colour space, hence the action of \(\Omega^A=\gamma\)
on \(\ell_j(V)\) in the second equality.
When \(J^A\) acts on \(V\), the contraction is unchanged.
The third and fourth equalities follow from the induction hypothesis
and~\eqref{eq:projected-product-rule}, respectively.
Since \(\ell_i\) commutes with ordinary derivatives, the same
argument applies to covariant derivatives after
expanding~\eqref{eq:n4-covariant-derivative}.

To study closure on the complexified space of open chains, we
apply~\eqref{eq:product-compatibility} to both orderings of
\(J^A\) and \(J^B\). Since \(\ell_i\) preserves Grassmann parity,
we obtain
\begin{equation}
 [J^A,J^B\}\triangleright\ell_i(U)
   =\ell_i\bigl([J^A,J^B\}\triangleright U\bigr).
 \label{eq:closure-inherited-bracket}
\end{equation}
In the superbracket on the right, contributions from distinct
sites cancel pairwise, since reversing the order of the two
actions introduces a factor \((-1)^{|J^A||J^B|}\).
It therefore suffices to apply \(\ell_i\) to the single-field
closure relation in the parent theory~\cite{Beisert:2018zxs}.
We find
\begin{equation}
 \begin{aligned}
 &\bigl([J^A,J^B\}-\ii f^{AB}{}_C J^C\bigr)
       \triangleright\ell_i(\mathcal X)\\
 &=\ell_i\bigl(G[\Lambda^{AB}]\triangleright\mathcal X\bigr)
   +\sum_r c^{AB}_{\mathcal X r}(x)\ell_i(E_r).
 \end{aligned}
 \label{eq:hidden-closure}
\end{equation}

The \(E_r\) denote the left-hand sides of the Dirac equations
of both chiralities, and the coefficients \(c^{AB}_{\mathcal X r}(x)\)
are already fixed by the superbracket in the parent theory.
Varying the \(ji\) block of the corresponding fermion field
in~\eqref{eq:projected-lagrangian} gives a sum of chains in the
\(ij\) block with the same field orderings and Grassmann signs
as in \(E_r\).
Thus the corresponding Dirac equation in the descendant theory
is precisely \(\ell_i(E_r)=0\).

The remaining term in~\eqref{eq:hidden-closure}
originates from a field-dependent gauge transformation
\(G[\Lambda^{AB}]\) in the parent theory. The question is whether
the algebra still closes up to ordinary gauge transformations in
the descendant theory. If the projected parameter transforms in the
adjoint representation, this term is indeed an ordinary gauge
transformation. With a bifundamental parameter, however, the
transformation changes the colour space of the rightmost index,
whereas each gauge group acts within its own.

These two types of parameters can be related by the same
R-symmetry generator that maps an unbroken supercharge to a
broken one. By the graded Jacobi identity, any ideal containing
these ordinary gauge transformations must also contain
transformations that change the gauge representation.
We therefore consider the ideal generated by the terms
in~\eqref{eq:hidden-closure} that survive on shell.
As we show in Appendix~\ref{app:closure}, the quotient by this
ideal is isomorphic to \(\mathfrak{psl}(4|4)\), the complexification
of \(\psu(2,2|4)\). The on-shell closure of the full superconformal
algebra thus involves more than ordinary gauge transformations.

\section{Projected Yangian}
\label{sec:projected-yangian}

\subsection{Projected transformations}

We define the level-one action on a single field by
\begin{equation}
 \widehat J^A\triangleright\ell_i(\mathcal X)=\ell_i(\widehat J^A\triangleright\mathcal X).
 \label{eq:projected-single-field}
\end{equation}
By~\eqref{eq:yangian-relations}, \(\widehat J^A\) transforms under
\(\mathrm{SU}(4)\) in the same way as \(J^A\) and hence has degree \(d_A\).
In the local terms, the level-one generator follows the same
product rule as its level-zero counterpart.

For the bilocal action, we follow the product
rule~\eqref{eq:projected-product-rule} and let \(\Omega^B\)
act on every field produced by \(J^C\),
\begin{equation}
 \begin{aligned}
 &(J^B\otimes\Omega^B J^C)\triangleright(\mathcal X\mathcal Y)\\
 &=(-1)^{|J^C||\mathcal X|}
 (J^B\triangleright\mathcal X)
 \bigl[\Omega^B\triangleright(J^C\triangleright\mathcal Y)\bigr].
 \end{aligned}
 \label{eq:bilocal-path}
\end{equation}
For a pair of broken generators, \(\Omega^B=\gamma\) restores
the colour contraction between the two factors.
At the right end of the chain, the changes due to \(J^C\) and
\(\gamma\) cancel, so the result lies in the original block.

We retain the full bilocal sum in~\eqref{eq:yangian-level-one}
and apply \(\ell_i\) to the chains produced by each term.
By linearity, the coefficients \(f^A{}_{BC}\) remain unchanged.
Combining the local and bilocal terms, we obtain
\begin{equation}
 \Delta_\circ\widehat J^A
 =\widehat J^A\otimes\Omega^A+1\otimes\widehat J^A
   +f^A{}_{BC}J^B\otimes\Omega^B J^C.
 \label{eq:projected-level-one}
\end{equation}

The coproduct~\eqref{eq:projected-level-one} extends the single-field
relation~\eqref{eq:projected-single-field} to every open chain \(U\)
in the parent theory. To verify this, we iterate the projected
coproduct on the first tensor factor. For a chain of length \(n\)
we obtain
\begin{widetext}
\begin{equation}
 \begin{split}
 \Delta_\circ^{(n-1)}\widehat J^A
 ={}&\sum_{k=1}^{n}1^{\otimes(k-1)}\otimes\widehat J^A
       \otimes(\Omega^A)^{\otimes(n-k)}\\
 &{}+f^A{}_{BC}\sum_{1\leq j<k\leq n}
       1^{\otimes(j-1)}\otimes J^B
       \otimes(\Omega^B)^{\otimes(k-j-1)}
       \otimes(\Omega^B J^C)\otimes(\Omega^A)^{\otimes(n-k)}.
 \end{split}
 \label{eq:projected-yangian-chain}
\end{equation}
\end{widetext}

Applying \(\ell_i\) to the local part of~\eqref{eq:yangian-chain}
gives the first sum in~\eqref{eq:projected-yangian-chain} by the
same argument as at level zero. In a bilocal term, preserving
the colour contractions to the right of \(k\) requires the
combined factor \(\Omega^B\Omega^C\).
Since conjugation by the orbifold element preserves the
superbracket and the invariant bilinear form, \(f^A{}_{BC}\ne0\)
implies \(\Omega^B\Omega^C=\gamma^{d_B+d_C}=\gamma^{d_A}=\Omega^A\).

The projected coproduct thus selects the same block of each
field as \(\ell_i\) does, term by term. Using this compatibility
relation and its level-zero counterpart in both orders, we can
evaluate the mixed superbracket in the parent theory,
\begin{equation}
 [J^A,\widehat J^B\}\triangleright\ell_i(U)
   =\ell_i\bigl([J^A,\widehat J^B\}\triangleright U\bigr).
\end{equation}

Just as two successive broken R-symmetry transformations can
restore closeability, two broken generators can contribute to
a single level-one transformation of degree zero.
We use the term \emph{projected Yangian} for the
symmetry structure that the \(\mathbb Z_2\) orbifold theory inherits
from the Yangian of \(\mathcal N=4\) SYM. The defining relations
of the Yangian remain our starting point. The orbifold projection
constrains how the generators act on open chains.

In the coproduct~\eqref{eq:yangian-momentum} of the level-one
momentum \(\widehat P\), each supercharge pair has overall sign
\(s_c^2=1\). For \(c=\underline{3},\underline{4}\), however, both
supercharges are broken, so \(\gamma\) acts on the second factor
in either ordering,
\begin{equation}
 \begin{split}
 \Delta_\circ\widehat P_{\dot\alpha\beta}
 ={}&\widehat P_{\dot\alpha\beta}\otimes1
       +1\otimes\widehat P_{\dot\alpha\beta}\\
 &{}-L^\rho{}_\beta\wedge P_{\dot\alpha\rho}
  -\bar L^{\dot\rho}{}_{\dot\alpha}\wedge P_{\dot\rho\beta}
  -D\wedge P_{\dot\alpha\beta}\\
  &{}-\frac{\ii}{2}\sum_{c=\underline{1}}^{\underline{2}}
        Q_{c\beta}\wedge\bar Q_{\dot\alpha}{}^c\\
 &{}-\frac{\ii}{2}\sum_{c=\underline{3}}^{\underline{4}}
       \bigl(Q_{c\beta}\otimes\gamma\bar Q_{\dot\alpha}{}^c
            +\bar Q_{\dot\alpha}{}^c\otimes\gamma Q_{c\beta}\bigr).
 \end{split}
 \label{eq:projected-momentum}
\end{equation}

\subsection{Weak invariance}

Varying the action with respect to a retained field
\(\mathcal X_{ij}\) opens the trace in~\eqref{eq:projected-lagrangian}
and gives an equation of motion in the \(ji\) block.
Since \(\widehat P\) has degree zero, both its local and bilocal
contributions remain in this block.

For \(\bar\Psi_{1,\dot\gamma\underline{1}}\), the left-hand side
of the Dirac equation is
\begin{equation}
 \begin{aligned}
 \breve{\bar\Psi}^{\underline{1}\dot\gamma}_1
 ={}&\ii\levicivita^{\dot\gamma\dot\epsilon}
          \levicivita^{\kappa\lambda}
          \nabla_{\dot\epsilon\kappa}\Psi^{\underline{1}}_{1,\lambda}\\
 &{}-\ii\levicivita^{\dot\gamma\dot\epsilon}
   \Bigl([\Phi_1^{\underline{12}},\bar\Psi_{1,\dot\epsilon \underline{2}}]\\
 &\quad{}+\sum_{f=\underline{3}}^{\underline{4}}
       (\Phi_{12}^{\underline{1}f}\bar\Psi_{21,\dot\epsilon f}
        -\bar\Psi_{12,\dot\epsilon f}\Phi_{21}^{\underline{1}f})\Bigr).
 \end{aligned}
 \label{eq:daughter-dirac}
\end{equation}
The subscript \(ij\) specifies the block of the chain as a whole.
For each ordering of the fields, their internal signs determine
the block of each field.

To simplify the bilocal calculation, we use the gauge-covariant
representation of the superconformal generators~\cite{Beisert:2018zxs},
in which translations act on matter fields by covariant derivatives.
In the kinetic term only the connection commutator
\([A_1,\Psi^{\underline{1}}_1]\) supplies two fields for the
bilocal action. Applying the bilocal part of~\eqref{eq:projected-momentum}
to this commutator and the Yukawa terms gives
\begin{equation}
 \begin{split}
 \widehat P_{\dot\alpha\beta,\mathrm{biloc}}
          \triangleright\breve{\bar\Psi}^{\underline{1}\dot\gamma}_1
 ={}&\ii\levicivita^{\dot\gamma\dot\epsilon}
       \bigl(\{\nabla_{\dot\epsilon\beta}\Phi^{\underline{1}f},
                      \bar\Psi_{\dot\alpha f}\}\bigr)_{11}\\
 &{}+\ii\levicivita^{\dot\gamma\dot\epsilon}
       \bigl(\{\Phi^{\underline{1}f},
                \nabla_{\dot\alpha\beta}\bar\Psi_{\dot\epsilon f}\}\bigr)_{11}\\
 &{}+\ii\krondelta_{\dot\alpha}^{\dot\gamma}
       \bigl(\{[\Phi^{\underline{1}f},\bar\Phi_{hf}],\Psi^h_\beta\}\bigr)_{11}.
 \end{split}
 \label{eq:daughter-dirac-bilocal}
\end{equation}
The terms proportional to \(x\) cancel
by~\eqref{eq:orbital-overlap-cancellation}. As shown in
Appendix~\ref{app:dirac-local}, the cancellation of the
\(\{\bar F,\Psi\}\) term requires both pairs of broken
supercharges in~\eqref{eq:projected-momentum}.

For the local action, we project the single-field transformations
of the parent theory~\cite{Beisert:2018zxs} onto the block
of the original field,
\begin{equation}
 \begin{aligned}
 \widehat P_{\dot\alpha\beta,\mathrm{loc}}
       \triangleright\Phi^{cd}&=0,\\
 \widehat P_{\dot\alpha\beta,\mathrm{loc}}
       \triangleright\Psi^c_\delta
       &=-\levicivita_{\beta\delta}
           \{\Phi^{ce},\bar\Psi_{\dot\alpha e}\},\\
 \widehat P_{\dot\alpha\beta,\mathrm{loc}}
       \triangleright\bar\Psi_{\dot\gamma d}
       &=-\levicivita_{\dot\alpha\dot\gamma}
           \{\bar\Phi_{de},\Psi^e_\beta\},\\
 \widehat P_{\dot\alpha\beta,\mathrm{loc}}
       \triangleright A_{\dot\gamma\delta}
       &=\frac{\ii}{4}\levicivita_{\dot\alpha\dot\gamma}
             \levicivita_{\beta\delta}
             \{\Phi^{ef},\bar\Phi_{ef}\}.
 \end{aligned}
 \label{eq:momentum-local}
\end{equation}
Adding the local and bilocal contributions
in~\eqref{eq:dirac-local-action} and~\eqref{eq:daughter-dirac-bilocal}
and using the reductions in Appendix~\ref{app:dirac-reductions},
we obtain the off-shell identity
\begin{equation}
 \begin{aligned}
 \widehat P_{\dot\alpha\beta}
       \triangleright\breve{\bar\Psi}^{\underline{1}\dot\gamma}_1
 &=-\krondelta_{\dot\alpha}^{\dot\gamma}\levicivita_{\beta\eta}
 \Bigl(\{\Phi_1^{\underline{12}},\breve\Psi^\eta_{1,\underline{2}}\}\\
 &\quad{}+\sum_{f=\underline{3}}^{\underline{4}}
       (\Phi_{12}^{\underline{1}f}\breve\Psi^\eta_{21,f}
        +\breve\Psi^\eta_{12,f}\Phi_{21}^{\underline{1}f})\Bigr).
 \end{aligned}
 \label{eq:daughter-dirac-identity}
\end{equation}
Varying \(\Psi^f_\eta\) gives the Dirac equation of opposite
chirality. Suppressing the block subscripts, we write its left-hand side as
\begin{equation}
 \breve\Psi^\eta_f
 =\ii\levicivita^{\eta\kappa}
    \left(\levicivita^{\dot\mu\dot\nu}
           \nabla_{\dot\mu\kappa}\bar\Psi_{\dot\nu f}
          -[\bar\Phi_{fh},\Psi^h_\kappa]\right).
 \label{eq:companion-dirac}
\end{equation}
Each term on the right-hand side of~\eqref{eq:daughter-dirac-identity}
contains a block of \(\breve\Psi\) from~\eqref{eq:companion-dirac}
and hence vanishes separately on shell.
The same calculation applies to the remaining fermion components
and their conjugates.

For a scalar or gauge field \(\mathcal X_{ij}\), we apply \(\ell_j\)
to the corresponding identity in the parent theory~\cite{Beisert:2018zxs}.
Since~\eqref{eq:projected-single-field} extends to arbitrary
open chains, the left-hand side gives the action of the projected
\(\widehat P\) on the \(ji\) block of the equation of motion.
Each term on the right contains a block of \(\breve{\mathcal X}_N\)
and hence vanishes on shell. Thus all equations of motion satisfy
the weak invariance condition~\eqref{eq:weak-invariance}.

\subsection{Strong invariance}

Weak invariance leaves the coefficients and the order of
the factors in~\eqref{eq:daughter-dirac-identity} undetermined.
Strong invariance further requires both to follow independently
from the variations of the projected field transformations.

In both terms on the right-hand side of~\eqref{eq:strong-condition},
we vary only the field transformation, keeping \(\breve{\mathcal X}_N\)
fixed. For a term \(U\mathcal X^M V\) in
\(\widehat P_{\mathrm{loc}}\triangleright\mathcal X^N\), varying
the indicated field gives
\(\tr(\breve{\mathcal X}_N U\,\variation\mathcal X^M V)\).
Bringing \(\variation\mathcal X^M\) to the front by graded cyclicity
leaves \(V\breve{\mathcal X}_N U\), up to a Grassmann sign.

For the overlap term, consider \(U\mathcal X^M V\) in
\(J^C\triangleright\mathcal X^N\). By~\eqref{eq:projected-product-rule},
only the action of \(J^B\) on \(U\) can change the colour block of
the varied field. We therefore select the required block of
\(\variation\mathcal X^M\) only after \(J^B\) has acted.
Up to Grassmann signs, the wedge product in~\eqref{eq:strong-condition}
gives the difference
\begin{equation}
 \begin{aligned}
  &\tr\Bigl(\breve{\mathcal X}_N (J^B\triangleright U)
       \bigl[\Omega^B\triangleright(\variation\mathcal X^M V)\bigr]\Bigr)\\
  &\quad{}-\tr\Bigl(\breve{\mathcal X}_N U\,\variation\mathcal X^M
       (J^B\triangleright V)\Bigr).
 \end{aligned}
\end{equation}

The overlap term vanishes for both Dirac equations
(Appendix~\ref{app:dirac-overlap}).
In the first term of~\eqref{eq:strong-condition}, differentiating
with respect to \(\bar\Psi\) selects the transformation of \(\Psi\)
in~\eqref{eq:momentum-local}. We use \(u_i,v_i,\ldots\) for the
colour indices of \(\mathrm{SU}(N)_i\) and suppress the spacetime
delta function. For \(\Psi^{\underline{3}}_{21,\eta}\) we obtain
\begin{equation}
 \frac{\variation\bigl[
       (\Phi_{21}^{\underline{31}})^{u_2}{}_{v_1}
       (\bar\Psi_{1,\dot\alpha \underline{1}})^{v_1}{}_{w_1}\bigr]}
      {\variation(\bar\Psi_{1,\dot\gamma \underline{1}})^{r_1}{}_{s_1}}
 =\krondelta_{\dot\alpha}^{\dot\gamma}
       (\Phi_{21}^{\underline{31}})^{u_2}{}_{r_1}
       \krondelta^{s_1}_{w_1}.
\end{equation}
Contracting \(w_1,u_2\) with
\((\breve\Psi^\eta_{12,\underline{3}})^{w_1}{}_{u_2}\) gives
\(\breve\Psi^\eta_{12,\underline{3}}\Phi_{21}^{\underline{31}}\).
For \(\Psi^{\underline{3}}_{12,\eta}\), the contraction gives the
opposite ordering
\(\Phi_{12}^{\underline{31}}\breve\Psi^\eta_{21,\underline{3}}\)
in the same \(11\) block.
Summing over the allowed blocks and using
\(\Phi^{f\underline{1}}=-\Phi^{\underline{1}f}\) gives
\begin{equation}
 -\breve{\mathcal X}_N
       \frac{\variation(\widehat P_{\dot\alpha\beta,\mathrm{loc}}
                         \triangleright\mathcal X^N)}
            {\variation\bar\Psi_{1,\dot\gamma \underline{1}}}
 =-\krondelta_{\dot\alpha}^{\dot\gamma}\levicivita_{\beta\eta}
       \bigl(\{\Phi^{\underline{1}f},\breve\Psi^\eta_f\}\bigr)_{11}.
 \label{eq:strong-dirac-source}
\end{equation}
Expanding the \(11\) block for each ordering, we find
that~\eqref{eq:strong-dirac-source} alone reproduces the sum of the
local and bilocal contributions in~\eqref{eq:daughter-dirac-identity},
including the order of the factors.

The overlap term in~\eqref{eq:strong-condition} is nevertheless
essential for the strong invariance of the full set of equations
of motion. For the scalar equation obtained by varying
\(\Phi_{12}^{\underline{13}}\), a direct calculation gives
\begin{equation}
 \widehat P_{\dot{1}2}\triangleright\breve\Phi_{21,\underline{13}}
 =-\frac{5\ii}{4}\Psi^{\underline{2}}_{2,2}
       \partialop_{\dot{1}2}\Psi^{\underline{4}}_{21,1}+\cdots .
\end{equation}
The first term on the right-hand side of~\eqref{eq:strong-condition}
and the overlap term contribute \(\ii/2\) and \(-7\ii/4\),
respectively, to the displayed coefficient. Both contributions
arise from expanding
\(\Psi^{\underline{2}}_{2,2}\breve{\bar\Psi}^{\underline{4}\dot2}_{21}\),
which vanishes on shell regardless of its coefficient.

We find that the projected \(\widehat P\) satisfies the strong
invariance condition~\eqref{eq:strong-condition} off shell for
every equation of motion of the descendant theory. We used computer
algebra to evaluate both sides independently for the six scalars,
the four fermions and their conjugates, and the gauge field, keeping
all spinor components of the fields and of \(\widehat P\).

Although the colour structure of the quiver constrains how the
generators act on open chains, the off-shell relation between
the transformations of the fields and those of their equations
of motion retains its form. The covariance of the interacting
equations under the projected \(\widehat P\) thus shows how a
hidden nonlocal symmetry of planar \(\mathcal N=4\) SYM survives
the orbifold projection.

\section{Twist construction}
\label{sec:twist}

\subsection{Discrete twist}

It is natural to ask whether the projected
coproducts~\eqref{eq:projected-level-zero} and~\eqref{eq:projected-level-one}
can be obtained from their counterparts in the parent theory by
the same Drinfeld twist.
In both coproducts, \(\gamma\) acts on the second factor precisely
when the transformation of the first reverses its internal sign.
This suggests letting the inverse twist act according
to the sign before the transformation and the twist itself
according to the sign afterwards.

We adjoin two Grassmann-even involutions \(\Pi\) and \(\gamma\)
to \(Y[\psu(2,2|4)]\). The first implements the Hopf algebra
automorphism induced by the orbifold element,
\begin{equation}
 \begin{aligned}
 \Pi^2&=1,\\
 \Pi J^A\Pi^{-1}&=(-1)^{d_A}J^A,\\
 \Pi\widehat J^A\Pi^{-1}&=(-1)^{d_A}\widehat J^A.
 \end{aligned}
\end{equation}
For the second involution we impose
\begin{equation}
 \gamma^2=1,\qquad [\Pi,\gamma]=0,\qquad
 [\gamma,J^A]=[\gamma,\widehat J^A]=0.
 \label{eq:twist-exchanges}
\end{equation}
The untwisted coproduct \(\Delta_0\) agrees with \(\Delta\) on
the Yangian. We take both involutions to be group-like,
\begin{equation}
 \Delta_0\Pi=\Pi\otimes\Pi,\quad
 \Delta_0\gamma=\gamma\otimes\gamma,\quad
 \varepsilon(\Pi)=\varepsilon(\gamma)=1,
 \label{eq:twist-group-like}
\end{equation}
where \(\varepsilon\) is the counit.

On fields, \(\Pi\) acts by the internal sign \(\sigma_{\mathcal X}\)
defined in~\eqref{eq:orbifold-projection}. At equal couplings the
field transformations are symmetric under the exchange \(\gamma\)
in~\eqref{eq:gamma-action}.

By~\eqref{eq:twist-group-like}, \(\Pi\) has eigenvalue \(+1\) on
closeable chains and \(-1\) on non-closeable chains.
Let \(p_0\) and \(p_1\) be the projectors onto the corresponding
eigenspaces,
\begin{equation}
 p_h=\frac{1+(-1)^h\Pi}{2},\quad
 p_hp_k=\krondelta_{hk}p_h,\quad p_0+p_1=1.
 \label{eq:twist-projectors}
\end{equation}
To apply \(\gamma\) to the second factor precisely when the
first has negative internal sign, we choose the Drinfeld twist
\begin{equation}
 \mathcal F=p_0\otimes1+p_1\otimes\gamma.
 \label{eq:discrete-twist}
\end{equation}
The twist acts on the full tensor product and need not
preserve colour contractions. Orthogonality of the
projectors and \(\gamma^2=1\) give
\(\mathcal F^{-1}=\mathcal F\). Since
\(\varepsilon(p_h)=\krondelta_{h0}\), it is normalized,
\begin{equation}
 (\varepsilon\otimes\mathrm{id})\mathcal F
   =(\mathrm{id}\otimes\varepsilon)\mathcal F=1.
\end{equation}
Equations~\eqref{eq:twist-group-like} and~\eqref{eq:twist-projectors} give
\(\Delta_0p_h=\sum_{k=0}^1p_k\otimes p_{h+k}\),
with indices understood modulo two. Hence
\begin{equation}
 \begin{aligned}
 (\Delta_0\otimes\mathrm{id})\mathcal F
   &=\sum_{h,k=0}^1p_h\otimes p_k\otimes\gamma^{h+k}
     =\mathcal F_{13}\mathcal F_{23},\\
 (\mathrm{id}\otimes\Delta_0)\mathcal F
   &=\sum_{h=0}^1p_h\otimes\gamma^h\otimes\gamma^h
     =\mathcal F_{12}\mathcal F_{13}.
 \end{aligned}
\end{equation}
Here \(\mathcal F_{ij}\) acts on tensor factors \(i\) and \(j\).
Since \(\Pi\) and \(\gamma\) are commuting Grassmann-even operators,
\(\mathcal F_{12}\), \(\mathcal F_{13}\) and \(\mathcal F_{23}\)
commute pairwise. This gives the two-cocycle condition
\begin{equation}
 \begin{aligned}
 \mathcal F_{12}(\Delta_0\otimes\mathrm{id})\mathcal F
   &=\mathcal F_{12}\mathcal F_{13}\mathcal F_{23}\\
   &=\mathcal F_{23}(\mathrm{id}\otimes\Delta_0)\mathcal F.
 \end{aligned}
 \label{eq:twist-cocycle}
\end{equation}

\subsection{Projected coproduct}

Let \(H_\gamma\) denote the subalgebra generated by \(J^A\),
\(\widehat J^A\) and \(\gamma\). The untwisted coproduct \(\Delta_0\)
maps \(H_\gamma\) into \(H_\gamma\otimes H_\gamma\).
Since the twist~\eqref{eq:discrete-twist} also involves \(\Pi\),
we need to verify that the same holds for the twisted coproduct
\(\Delta_{\mathcal F}(T)=\mathcal F\Delta_0(T)\mathcal F^{-1}\).

It suffices to show that conjugation by \(\mathcal F\) preserves
\(H_\gamma\otimes H_\gamma\). We find
\begin{equation}
 \begin{aligned}
 \mathcal F(T\otimes T')\mathcal F^{-1}
   &=\sum_{h,k=0}^1p_hTp_k\otimes\gamma^hT'\gamma^k\\
   &=\sum_{h=0}^1Tp_{h+d_T}\otimes\gamma^{d_T}T'\\
   &=T\otimes\gamma^{d_T}T'.
 \end{aligned}
 \label{eq:twist-conjugation}
\end{equation}
Here \(T,T'\in H_\gamma\), with \(T\) of degree \(d_T\).
For the second equality, we use \(p_hT=Tp_{h+d_T}\) together
with the relations~\eqref{eq:twist-exchanges}.
The last equality follows from \(p_0+p_1=1\).

Applying~\eqref{eq:twist-conjugation} to the Yangian coproducts
reproduces~\eqref{eq:projected-level-zero} and~\eqref{eq:projected-level-one}.
Since \(\gamma\otimes\gamma\) commutes with \(\mathcal F\),
we have \(\Delta_{\mathcal F}(\gamma)=\Delta_0(\gamma)=\gamma\otimes\gamma\).
Hence
\begin{equation}
 \left.\Delta_{\mathcal F}\right|_{H_\gamma}=\Delta_\circ.
\end{equation}
The two-cocycle condition~\eqref{eq:twist-cocycle} ensures the
coassociativity of \(\Delta_{\mathcal F}\)~\cite{Pfeiffer:2000hb}
and hence of \(\Delta_\circ\).

The same discrete twist thus accounts for the exchange of
colour spaces required to preserve the contractions
in~\eqref{eq:projected-product-rule} and~\eqref{eq:projected-yangian-chain}.
Once the action on individual fields is specified
by~\eqref{eq:level-zero-single-field} and~\eqref{eq:projected-single-field},
the iterated coproduct determines the action on open chains of
arbitrary length.

\section{Conclusion}
\label{sec:conclusion}

Our results clarify how the nonlocal symmetry of planar
\(\mathcal N=4\) SYM survives the \(\mathbb Z_2\) projection in
the form of the projected Yangian.
We have extended the construction of the hidden R-symmetry to
all superconformal generators on open chains.
The resulting nonlocal transformations respect the colour
structure of the quiver and preserve the equations of motion
of the interacting theory. The projected coproducts admit a
common algebraic interpretation in terms of a discrete Drinfeld twist.

It remains to understand how the defining relations of
\(Y[\psu(2,2|4)]\), including the Serre relations, should be
formulated on open chains, where terms inherited from gauge
transformations in the parent theory can change the gauge
representation.
A further question is whether the nonlinear action
of the level-one generators on a single field and the projected coproducts
admit a common algebraic description. It would also be
interesting to understand how the projected Yangian can act
consistently on cyclic states when intermediate chains need
not be closeable.

The strong invariance condition for the equations of motion
provides a starting point for formulating projected Yangian
invariance of the classical action, where the bilocal terms
must respect the cyclicity of the colour trace~\cite{Beisert:2018zxs,Beisert:2024wqq}.
In the planar limit, one could then adapt the methods
of~\cite{Beisert:2018ijg} to derive Ward identities for the
projected Yangian in the gauge-fixed theory. Of particular
interest is whether these
identities impose constraints on colour-ordered correlation
functions of the orbifold fields beyond those implied by
\(\mathcal N=2\) superconformal symmetry alone.

On the AdS side, one could seek the nonlocal worldsheet charges
corresponding to the projected Yangian and determine how the
orbifold boundary conditions affect them. In the gauge theory,
varying the two couplings independently would test whether the
projected Yangian admits a deformation away from the orbifold
point. Extending the construction to other affine ADE quiver
theories~\cite{Lawrence:1998ja} would help distinguish features
specific to the \(\mathbb Z_2\) projection from those common
to a wider class of orbifold theories.

\begin{acknowledgments}
This research was supported by the National Natural Science Foundation
of China under Grant No.~12475073, and by National Science Foundation
of China under Grant No.~12547104.

The authors conceived the overall ideas and performed all calculations
presented in this paper. AI tools were used to check formulas and to
improve the English language and readability of the manuscript.
The authors have thoroughly reviewed all AI-assisted outputs and
take full responsibility for the content of the manuscript.
\end{acknowledgments}

\appendix
\section{Closure}
\label{app:closure}

\subsection{Equations of motion under the orbifold projection}

Let \(\mathcal E\) be the two-sided differential ideal generated
by the equations of motion in the parent theory. Its elements
are finite linear combinations of terms of the form
\begin{equation}
 U\bigl(\partialop_{\dot\alpha_1\beta_1}\cdots
        \partialop_{\dot\alpha_n\beta_n}\breve{\mathcal X}_M\bigr)V,
 \qquad n\geq 0,
\end{equation}
where \(U\) and \(V\) are local polynomials in the fields and
their derivatives with possibly coordinate-dependent coefficients.
We define \(\mathcal E_\circ\) analogously in the descendant theory.
Since the equations of motion project block by block and ordinary
derivatives commute with \(\ell_i\), we have
\begin{equation}
 \mathcal E_\circ=\bigoplus_{i=1,2}\ell_i(\mathcal E).
 \label{eq:projected-eom-ideal}
\end{equation}
By~\eqref{eq:strong-level-zero}, the generators \(J^A\) preserve
\(\mathcal E\) in the parent theory. Together with
\eqref{eq:product-compatibility} and~\eqref{eq:projected-eom-ideal},
this implies
\begin{equation}
 J^A\triangleright\ell_i(E)
   =\ell_i(J^A\triangleright E)\in\mathcal E_\circ,
 \qquad E\in\mathcal E.
\end{equation}
The projected generators thus act on open chains modulo the
equations of motion.

Let \(\mathfrak l\) be the complex Lie superalgebra generated by
these actions and \(\mathfrak h\) the ideal in \(\mathfrak l\)
generated by the on-shell remainders
\([J^A,J^B\}-\ii f^{AB}{}_C J^C\) in~\eqref{eq:hidden-closure}.

\subsection{Gauge transformations under the orbifold projection}

Let \(\Lambda\) be a covariant expression in the fields of the
parent theory with definite Grassmann parity and internal sign,
such as the parameter \(\Lambda^{AB}\) in~\eqref{eq:hidden-closure}.
For an open chain \(U\) in the same theory, we define the
projection \(G_\circ[\Lambda]\) of \(G[\Lambda]\) by
\begin{equation}
 G_\circ[\Lambda]\triangleright\ell_i(U)
   =\ell_i\bigl(G[\Lambda]\triangleright U\bigr).
 \label{eq:projected-gauge-action}
\end{equation}
If \(U\) consists of matter fields, \(G[\Lambda]\) acts by the
graded commutator \([\Lambda,U\}\)~\cite{Beisert:2018zxs,Beisert:2018ijg}.
Write \(U_{ij}=\ell_i(U)\) and \(\Lambda_i=\ell_i(\Lambda)\),
with \(\Lambda_i\) in the \(ik\) block. We obtain
\begin{equation}
 G_\circ[\Lambda]\triangleright U_{ij}
   =\Lambda_i(\Omega_\Lambda\triangleright U_{ij})
      -(-1)^{|\Lambda||U|}U_{ij}\Lambda_j.
 \label{eq:closure-gauge}
\end{equation}
The first contraction requires
\(\Omega_\Lambda\triangleright U_{ij}=\ell_k(U)\), while the
second selects \(\Lambda_j\).
Hence \(\Omega_\Lambda=1\) for an adjoint parameter and
\(\Omega_\Lambda=\gamma\) for a bifundamental parameter.

For the gauge field, the derivative of the parameter also contributes,
\begin{equation}
 \begin{aligned}
 G_\circ[\Lambda]\triangleright A_{i,\dot\alpha\beta}
   &=\ii\nabla_{\dot\alpha\beta}\Lambda_i\\
   &=\ii\partialop_{\dot\alpha\beta}\Lambda_i
    -A_{i,\dot\alpha\beta}\Lambda_i+\Lambda_i A_{k,\dot\alpha\beta}.
 \end{aligned}
 \label{eq:closure-gauge-connection}
\end{equation}
For an adjoint parameter, \(k=i\) and \(\Omega_\Lambda=1\), so
\eqref{eq:closure-gauge} and~\eqref{eq:closure-gauge-connection}
reduce to ordinary gauge transformations.

Consider an open chain \(UV\) of matter fields in the descendant
theory, with \(U\) in the \(ij\) block.
The action~\eqref{eq:closure-gauge} obeys a product rule of the
same form as~\eqref{eq:projected-product-rule},
\begin{equation}
 \begin{aligned}
 G_\circ[\Lambda]\triangleright(UV)
 ={}&(G_\circ[\Lambda]\triangleright U)(\Omega_\Lambda\triangleright V)\\
 &{}+(-1)^{|\Lambda||U|}U(G_\circ[\Lambda]\triangleright V).
 \end{aligned}
\end{equation}
Substituting~\eqref{eq:closure-gauge} on the right, we find that
the two terms with \(\Lambda_j\) between \(U\) and \(V\) cancel.

\subsection{Superbrackets with field-dependent parameters}

When transformations are composed, the second also acts on
any field-dependent parameter introduced by the first.
By~\eqref{eq:product-compatibility} and~\eqref{eq:projected-gauge-action},
we can evaluate the superbrackets before applying \(\ell_i\).
For covariant parameters \(\lambda,\mu\) of definite Grassmann
parity and internal sign, the graded versions of the relations
in the parent theory~\cite{Beisert:2018ijg} give
\begin{equation}
 \begin{aligned}
 \lbrack J^A,G_\circ[\lambda]\}
   &=G_\circ[J^A\triangleright\lambda],\\
 \lbrack G_\circ[\lambda],G_\circ[\mu]\}
   &=G_\circ\bigl[[\lambda,\mu\}\bigr].
 \end{aligned}
 \label{eq:projected-gauge-brackets}
\end{equation}
For a matter field \(\mathcal X\) in the parent theory, we have
\begin{equation}
 \begin{aligned}
 &[J^A,G[\lambda]\}\triangleright\mathcal X\\
 &=J^A\triangleright[\lambda,\mathcal X\}
   -(-1)^{|J^A||\lambda|}[\lambda,J^A\triangleright\mathcal X\}\\
 &=[J^A\triangleright\lambda,\mathcal X\},
 \end{aligned}
 \label{eq:superconformal-gauge-matter}
\end{equation}
and
\begin{equation}
 \begin{aligned}
 &[G[\lambda],G[\mu]\}\triangleright\mathcal X\\
 &=\bigl[\lambda,[\mu,\mathcal X\}\bigr\}
   -(-1)^{|\lambda||\mu|}\bigl[\mu,[\lambda,\mathcal X\}\bigr\}\\
 &=\bigl[[\lambda,\mu\},\mathcal X\bigr\}.
 \end{aligned}
 \label{eq:gauge-gauge-matter}
\end{equation}
Gauge covariance gives the first equality in each calculation.
The second equality follows from the graded Leibniz rule
in~\eqref{eq:superconformal-gauge-matter} and the graded Jacobi
identity in~\eqref{eq:gauge-gauge-matter}.
For the gauge field, the inhomogeneous term
in~\eqref{eq:closure-gauge-connection} supplies the derivative
of the resulting parameter in both brackets.

For a pair of unbroken supercharges, the on-shell anticommutator
in the parent theory~\cite{Beisert:2018zxs} projects to an
ordinary gauge transformation,
\begin{equation}
 \{Q_{\underline{1}1},Q_{\underline{2}2}\}
   =2\ii G_\circ[\Phi^{\underline{34}}].
\end{equation}
The broken R-symmetry generator \(R^{\underline{2}}{}_{\underline{3}}\)
acts on the two supercharges as
\begin{equation}
 \begin{aligned}
 \lbrack R^{\underline{2}}{}_{\underline{3}},Q_{\underline{1}1}\rbrack&=0,\\
 \lbrack R^{\underline{2}}{}_{\underline{3}},Q_{\underline{2}2}\rbrack
   &=-Q_{\underline{3}2}.
 \end{aligned}
\end{equation}
The graded Jacobi identity and the first relation
in~\eqref{eq:projected-gauge-brackets} then give
\begin{equation}
 \begin{aligned}
 \{Q_{\underline{1}1},Q_{\underline{3}2}\}
   &=-[R^{\underline{2}}{}_{\underline{3}},
         \{Q_{\underline{1}1},Q_{\underline{2}2}\}]\\
   &=-2\ii G_\circ[R^{\underline{2}}{}_{\underline{3}}
                      \triangleright\Phi^{\underline{34}}]\\
   &=-2\ii G_\circ[\Phi^{\underline{24}}].
 \end{aligned}
\end{equation}
Applying~\eqref{eq:closure-gauge} with the bifundamental
parameter \(\Phi^{\underline{24}}\), we find
\begin{equation}
 \{Q_{\underline{1}1},Q_{\underline{3}2}\}
        \triangleright\Phi_1^{\underline{12}}
 =-2\ii\bigl(\Phi_{12}^{\underline{24}}\Phi_2^{\underline{12}}
             -\Phi_1^{\underline{12}}\Phi_{12}^{\underline{24}}\bigr).
 \label{eq:closure-charged-example}
\end{equation}
The transformation maps the \(11\) block to the \(12\) block.
Every purely scalar term in the equations of motion contains
a derivative or at least three fields. The quadratic expression
in undifferentiated scalars in~\eqref{eq:closure-charged-example}
therefore survives on shell.

\subsection{The on-shell superconformal algebra}

Denote the abstract generators of \(\mathfrak{psl}(4|4)\) by \(T^A\)
and consider the map
\begin{equation}
 \begin{aligned}
 \rho:\mathfrak{psl}(4|4)&\longrightarrow\mathfrak l/\mathfrak h,\\
 T^A&\longmapsto J^A+\mathfrak h.
 \end{aligned}
\end{equation}
By the definition of \(\mathfrak h\), this map preserves the
superbracket,
\begin{equation}
 [\rho(T^A),\rho(T^B)\}=\ii f^{AB}{}_C\rho(T^C).
\end{equation}
It is surjective since the \(J^A\) generate \(\mathfrak l\).
By simplicity of \(\mathfrak{psl}(4|4)\), it remains to show
that \(\rho\) is nonzero.

By~\eqref{eq:closure-inherited-bracket}, \eqref{eq:hidden-closure}
and~\eqref{eq:projected-gauge-action}, the generators of
\(\mathfrak h\) take the form
\begin{equation}
 [J^A,J^B\}-\ii f^{AB}{}_C J^C=G_\circ[\Lambda^{AB}]
\end{equation}
on shell. Each term in \(\Lambda^{AB}\) contains at least one
field. The two operations on the parameters
in~\eqref{eq:projected-gauge-brackets} preserve this property,
since \(J^A\) acts on each field by terms at least linear in the
fields. Hence, by~\eqref{eq:closure-gauge}, every element of
\(\mathfrak h\) acts on scalars by terms at least quadratic in
the fields.

Consider now the linear action
\begin{equation}
 R^{\underline{3}}{}_{\underline{2}}
 \triangleright\Phi_1^{\underline{12}}=\Phi_{12}^{\underline{13}}.
\end{equation}
Since the linearized scalar equations contain two derivatives,
this undifferentiated term survives on shell.
Thus \(R^{\underline{3}}{}_{\underline{2}}\notin\mathfrak h\),
and \(\rho\) is nonzero. We conclude that \(\rho\) is an
isomorphism,
\begin{equation}
 \mathfrak l/\mathfrak h\simeq\mathfrak{psl}(4|4).
\end{equation}

\section{Dirac calculation}
\label{app:dirac-details}

\subsection{Component transformations}

We use the supercharge transformations of the parent
theory~\cite{Beisert:2018zxs}.
On the scalar and gauge fields they read
\begin{equation}
 \begin{aligned}
 Q_{a\beta}\triangleright\Phi^{cd}
    &=\krondelta_a^c\Psi^d_\beta-\krondelta_a^d\Psi^c_\beta,\\
 \bar Q_{\dot\alpha}{}^b\triangleright\Phi^{cd}
    &=\levicivita^{bcde}\bar\Psi_{\dot\alpha e},\\
 Q_{a\beta}\triangleright A_{\dot\gamma\delta}
    &=-\ii\levicivita_{\beta\delta}\bar\Psi_{\dot\gamma a},\\
 \bar Q_{\dot\alpha}{}^b\triangleright A_{\dot\gamma\delta}
    &=-\ii\levicivita_{\dot\alpha\dot\gamma}\Psi^b_\delta.
 \end{aligned}
 \label{eq:appendix-bosons}
\end{equation}
On the fermions we have
\begin{equation}
 \begin{aligned}
 Q_{a\beta}\triangleright\Psi^c_\delta
   &=-2\krondelta_a^c F_{\beta\delta}
      +\ii\levicivita_{\beta\delta}[\Phi^{ce},\bar\Phi_{ae}],\\
 \bar Q_{\dot\alpha}{}^b\triangleright\Psi^c_\delta
   &=2\ii\nabla_{\dot\alpha\delta}\Phi^{bc},\\
 Q_{a\beta}\triangleright\bar\Psi_{\dot\gamma d}
   &=2\ii\nabla_{\dot\gamma\beta}\bar\Phi_{ad},\\
 \bar Q_{\dot\alpha}{}^b\triangleright\bar\Psi_{\dot\gamma d}
   &=-2\krondelta_d^b\bar F_{\dot\alpha\dot\gamma}
      -\ii\levicivita_{\dot\alpha\dot\gamma}
          [\Phi^{be},\bar\Phi_{de}].
 \end{aligned}
 \label{eq:appendix-supercharges}
\end{equation}
For a fermion in the \(ij\) block, we apply \(\ell_i\) separately
to the two orderings in the scalar commutator.
The Kronecker deltas in~\eqref{eq:appendix-supercharges}
select a field strength only when the supercharge and fermion
carry the same \(\mathrm{SU}(4)\) index. The field strength then
transforms in the adjoint representation of \(\mathrm{SU}(N)_i\).

\subsection{Local and bilocal contributions}
\label{app:dirac-local}

For a Grassmann-even variation \(\variation\) that preserves the
external colour indices of \(\mathcal X_{ij}\), the covariant
derivative varies as
\begin{equation}
 \begin{aligned}
 \variation(\nabla_{\dot\alpha\beta}\mathcal X_{ij})
   ={}&\nabla_{\dot\alpha\beta}\variation\mathcal X_{ij}\\
   &{}+\ii(\variation A_{i,\dot\alpha\beta})\mathcal X_{ij}
  -\ii\mathcal X_{ij}(\variation A_{j,\dot\alpha\beta}).
 \end{aligned}
\end{equation}
The local action of \(\widehat P\) satisfies both conditions,
so we may set
\(\variation\mathcal X=\widehat P_{\mathrm{loc}}\triangleright\mathcal X\).
For the fermion in~\eqref{eq:daughter-dirac}, \(i=j=1\) and the
two connection terms form a commutator. Since
\(\widehat P_{\mathrm{loc}}\) annihilates the scalar, only
\(\bar\Psi\) contributes in the Yukawa term. Applying
\eqref{eq:momentum-local} to \(\Psi\), \(A_1\) and \(\bar\Psi\)
gives the three terms below in that order,
\begin{equation}
 \begin{split}
 \widehat P_{\dot\alpha\beta,\mathrm{loc}}
       \triangleright\breve{\bar\Psi}^{\underline{1}\dot\gamma}_1
 ={}&-\ii\levicivita^{\dot\gamma\dot\epsilon}
       \bigl(\nabla_{\dot\epsilon\beta}
               \{\Phi^{\underline{1}f},\bar\Psi_{\dot\alpha f}\}\bigr)_{11}\\
 &{}+\frac{\ii}{4}\krondelta_{\dot\alpha}^{\dot\gamma}
       \bigl([\{\Phi^{ab},\bar\Phi_{ab}\},\Psi^{\underline{1}}_\beta]\bigr)_{11}\\
 &{}+\ii\krondelta_{\dot\alpha}^{\dot\gamma}
       \bigl([\Phi^{\underline{1}f},
                \{\bar\Phi_{fh},\Psi^h_\beta\}]\bigr)_{11}.
 \end{split}
 \label{eq:dirac-local-action}
\end{equation}

In the bilocal contribution~\eqref{eq:daughter-dirac-bilocal},
the terms proportional to \(x\) cancel among \(D,L,\bar L\)
by~\eqref{eq:orbital-overlap-cancellation}. This leaves the scaling
part \(D_0\) of \(D\) and the spin parts of \(L\) and \(\bar L\).
In the Yukawa commutator, reversing the fields also reverses the sign
of the wedge, so the two orderings add. Using \(D_0\triangleright\Phi=-\ii\Phi\),
\(D_0\triangleright\bar\Psi=-(3\ii/2)\bar\Psi\) and
\(P\triangleright\mathcal X=\ii\nabla\mathcal X\), we obtain
\begin{equation}
 -(D_0\wedge P)\triangleright[\Phi,\bar\Psi]
 =\frac32\{\nabla\Phi,\bar\Psi\}-\{\Phi,\nabla\bar\Psi\}.
\end{equation}

In the connection commutator, \(P\) acting on \(A_1\)
gives \(\ii\) times the field strength in~\eqref{eq:n4-field-strength}.
The other generator acts on the fermion through \(D_0\)
or the spin part of \(L\)~\cite{Beisert:2018zxs},
\begin{equation}
 \begin{aligned}
 D_0\triangleright\Psi_\lambda&=-\frac32\ii\Psi_\lambda,\\
  (L_{\mathrm{spin}})^\rho{}_\beta\triangleright\Psi_\lambda
   &=-\ii\krondelta^\rho_\lambda\Psi_\beta
   +\frac{\ii}{2}\krondelta^\rho_\beta\Psi_\lambda.
 \end{aligned}
\end{equation}
After contracting the spinor indices in~\eqref{eq:daughter-dirac},
we group the terms by field strength. In each coefficient the
contributions from \(D_0\) and \(L_{\mathrm{spin}}\) appear in
that order,
\begin{equation}
 \begin{aligned}
 &\Bigl(\frac32-\frac12\Bigr)
 \krondelta_{\dot\alpha}^{\dot\gamma}\levicivita^{\kappa\lambda}
 \{F_{1,\beta\lambda},\Psi^{\underline{1}}_{1,\kappa}\}\\
 &{}+\Bigl(\frac32+\frac32\Bigr)
 \levicivita^{\dot\gamma\dot\epsilon}
 \{\bar F_{1,\dot\alpha\dot\epsilon},\Psi^{\underline{1}}_{1,\beta}\}.
 \end{aligned}
 \label{eq:dirac-field-strengths}
\end{equation}
In the \(F\) term, the part of \(L_{\mathrm{spin}}\) proportional
to \(\krondelta^\rho_\lambda\) contracts the symmetric
\(F_{\lambda\kappa}\) with \(\levicivita^{\kappa\lambda}\)
and thus drops out.

For a pair of supercharges the Grassmann sign
in~\eqref{eq:bilocal-path} changes when the fermion moves from
the second site to the first. The two orderings in each
commutator of~\eqref{eq:daughter-dirac} therefore add.
In the connection term only \(c=\underline{1}\) can produce
\(F\). The factors of \(\ii\) in the kinetic term and in the
connection~\eqref{eq:n4-covariant-derivative} reverse the sign
of the prefactor in~\eqref{eq:projected-momentum}.
The factors \(-\ii\) and \(-2\) come from \(\bar Q\) acting on
\(A_1\) and \(Q\) acting on \(\Psi^{\underline{1}}_1\),
respectively.

In the Yukawa term, \(\bar Q_{\dot\alpha}{}^c\) acting on
\(\bar\Psi_{\dot\epsilon f}\) produces
\(-2\bar F_{\dot\alpha\dot\epsilon}\) only for \(c=f\).
For \(f\ne\underline{1}\),
\(Q_{f\beta}\triangleright\Phi^{\underline{1}f}
=-\Psi^{\underline{1}}_\beta\) with no sum over \(f\).
For \(f=\underline{3},\underline{4}\), the factor \(\gamma\)
in~\eqref{eq:projected-momentum} maps the second transformed field
from the \(22\) block to the \(11\) block in either ordering.
All three pairs thus contribute to the same anticommutator.
The coefficients per pair, including the Yukawa factor \(-\ii\)
in the second line, are
\begin{equation}
 \begin{alignedat}{3}
 \{F,\Psi\}:&\quad
    &\frac{\ii}{2}(-\ii)(-2)&=-1,\quad
    &c&=\underline{1},\\
 \{\bar F,\Psi\}:&\quad
    &(-\ii)\Bigl(-\frac{\ii}{2}\Bigr)(-1)(-2)&=-1,\quad
    &c&=\underline{2},\underline{3},\underline{4}.
 \end{alignedat}
\end{equation}
A single pair cancels the \(F\) term in~\eqref{eq:dirac-field-strengths},
whereas all three pairs in the second line are needed to cancel
the \(\bar F\) term.

\subsection{Derivative and scalar reductions}
\label{app:dirac-reductions}

After the \(\nabla\Phi\) terms in~\eqref{eq:dirac-local-action}
and~\eqref{eq:daughter-dirac-bilocal} cancel, the remaining
difference is antisymmetric in the two dotted indices and hence
proportional to \(\levicivita_{\dot\alpha\dot\epsilon}\).
Contracting with \(\levicivita^{\dot\gamma\dot\epsilon}\)
gives the spinor contraction in the kinetic term
of~\eqref{eq:companion-dirac},
\begin{equation}
 \begin{aligned}
 &\levicivita^{\dot\gamma\dot\epsilon}
    \bigl(\{\Phi^{\underline{1}f},
       \nabla_{\dot\alpha\beta}\bar\Psi_{\dot\epsilon f}
       -\nabla_{\dot\epsilon\beta}\bar\Psi_{\dot\alpha f}\}\bigr)_{11}\\
 &=
 \krondelta_{\dot\alpha}^{\dot\gamma}
    \bigl(\{\Phi^{\underline{1}f},
       \levicivita^{\dot\mu\dot\nu}
       \nabla_{\dot\mu\beta}\bar\Psi_{\dot\nu f}\}\bigr)_{11}.
 \end{aligned}
 \label{eq:dirac-derivative-reduction}
\end{equation}

For the cubic terms we use the totally antisymmetric combination
\begin{equation}
 \begin{aligned}
 &\{\Phi^{ab},\Phi^{cd}\}-\{\Phi^{ac},\Phi^{bd}\}
 +\{\Phi^{ad},\Phi^{bc}\}\\
 &=\frac14\levicivita^{abcd}\{\Phi^{ef},\bar\Phi_{ef}\}.
 \end{aligned}
\end{equation}
Contracting with \(\levicivita_{abcd}\) and using~\eqref{eq:n4-reality}
fixes the coefficient. Contracting instead with \(\levicivita_{hbcd}\)
and using \(\bar\Phi_{hb}=-\bar\Phi_{bh}\) gives, after relabelling
the indices,
\begin{equation}
 \{\Phi^{df},\bar\Phi_{fh}\}
   =-\frac14\krondelta_h^d\{\Phi^{ab},\bar\Phi_{ab}\}.
 \label{eq:scalar-ordered-identity}
\end{equation}
This reduction preserves the order of the colour matrices and
therefore holds in each block. Removing the common factor
\(\ii\krondelta_{\dot\alpha}^{\dot\gamma}\) from the cubic terms
of~\eqref{eq:dirac-local-action} and~\eqref{eq:daughter-dirac-bilocal}
gives
\begin{align}
 \begin{split}
 &\biggl(\frac14[\{\Phi^{ab},\bar\Phi_{ab}\},\Psi^{\underline{1}}_\beta]
       +\{[\Phi^{\underline{1}f},\bar\Phi_{hf}],\Psi^h_\beta\}\\
 &\quad{}+[\Phi^{\underline{1}f},\{\bar\Phi_{fh},\Psi^h_\beta\}]\biggr)_{11}\\
 &=
 \biggl(\frac14[\{\Phi^{ab},\bar\Phi_{ab}\},\Psi^{\underline{1}}_\beta]
       +[\{\Phi^{\underline{1}f},\bar\Phi_{fh}\},\Psi^h_\beta]\\
 &\quad{}-\{\Phi^{\underline{1}f},[\bar\Phi_{fh},\Psi^h_\beta]\}\biggr)_{11}\\
 &=-\bigl(\{\Phi^{\underline{1}f},
                    [\bar\Phi_{fh},\Psi^h_\beta]\}\bigr)_{11}.
 \end{split}
\end{align}
For the first equality we use \(\bar\Phi_{hf}=-\bar\Phi_{fh}\)
and regroup the last two terms to expose the scalar
anticommutator. In the second equality, the first two
commutators cancel by~\eqref{eq:scalar-ordered-identity}.
The remaining Yukawa term and the kinetic term
in~\eqref{eq:dirac-derivative-reduction} now appear in the same
anticommutator with \(\Phi^{\underline{1}f}\). Restoring the
factor \(\ii\krondelta_{\dot\alpha}^{\dot\gamma}\) gives the
off-shell identity~\eqref{eq:daughter-dirac-identity}.

\subsection{Vanishing of the overlap term}
\label{app:dirac-overlap}

For either Dirac equation the functional derivative in the
overlap term of~\eqref{eq:strong-condition} must remove a fermion
from \(J^C\triangleright\mathcal X^N\) and leave a field for
\(J^B\) to act on. If \(J^C\) is a supercharge, its action
on a boson gives a single fermion by~\eqref{eq:appendix-bosons},
so removing it leaves no field. Its action on a fermion gives
only bosonic terms by~\eqref{eq:appendix-supercharges}.

Using the action of the spacetime generators
in~\cite{Beisert:2018zxs}, we first collect the
terms linear in the common coordinate \(x\). The trace subtractions
in \(L\) and \(\bar L\) cancel the corresponding part of \(D\).
The remaining terms in~\eqref{eq:projected-momentum} combine as
\begin{equation}
 \begin{aligned}
 &\bigl[-L^\rho{}_\beta\wedge P_{\dot\alpha\rho}
 -\bar L^{\dot\rho}{}_{\dot\alpha}\wedge P_{\dot\rho\beta}
 -D\wedge P_{\dot\alpha\beta}\bigr]_{\text{linear in }x}\\
 &=x^{\rho\dot\sigma}
   \bigl(P_{\dot\sigma\beta}\wedge P_{\dot\alpha\rho}
       +P_{\dot\alpha\rho}\wedge P_{\dot\sigma\beta}\bigr)=0.
 \end{aligned}
 \label{eq:orbital-overlap-cancellation}
\end{equation}
This cancellation extends to the overlap term because the functional
derivative acts only on the fields, leaving the common factor
\(x^{\rho\dot\sigma}\) unchanged.

The spin and scaling parts of \(L,\bar L,D\) act linearly on
matter. When one of them acts as \(J^C\), the derivative
therefore leaves no field. For \(J^C=P\), only the commutator in
\(P\triangleright\Psi=\ii\partialop\Psi-[A,\Psi]\) is nonlinear.
Differentiating with respect to \(\Psi\) leaves \(A\) for
\(J^B\) to act on, but the same spin and scaling parts act
trivially on \(A\) in the gauge-covariant representation.
The argument also applies to \(\bar\Psi\), so the overlap term
vanishes for both chiralities.

\bibliographystyle{apsrev4-2}

\end{document}